\documentclass[10pt,conference,letterpaper]{IEEEtran}
\usepackage[T1]{fontenc}
\usepackage{amsmath,amssymb}
\usepackage{booktabs,tabularx,array}
\usepackage{cite}
\usepackage{microtype}
\usepackage{xurl}
\usepackage[hidelinks]{hyperref}
\hypersetup{pdftitle={Beyond Verified Code: Residual Proof Admission for Agentic Engineering},pdfauthor={Christopher Koch}}
\newcommand{\RPA}{\textsc{RPA}}

\newcommand{\Adeq}{\mathsf{Adequate}}

\newtheorem{proposition}{Proposition}
\newtheorem{definition}{Definition}
\begin{document}
\title{Beyond Verified Code: Residual Proof Admission for Agentic Engineering}
\author{\IEEEauthorblockN{Christopher Koch}}
\maketitle

\begin{abstract}
A proof-producing agent may satisfy a verifier while establishing less than the approved requirement demands. Residual Proof Admission (RPA) combines scope-aligned conditional certificates over a fixed operating domain and returns the forbidden outcomes they do not exclude. We characterize adequacy, repair, requirement transport, and exact loss of adequacy under certificate withdrawal. Exclusion-support sets identify minimal withdrawal cuts; shared checker dependencies are treated as common causes, not independent evidence. A finite implementation agrees with a separate implementation-enumerating oracle on 425,984 configurations. A further 786,432 withdrawal configurations validate the support index, including 160,356 checks of the cut characterization from adequate baselines. An SMT-LIB prototype executes 123 queries with Z3 on 23 constructed expression-level cases and four diagnostics. All 27 local contract checks for the 23 main cases pass, yet nine programs violate their requirements; RPA rejects those cases and separately identifies five correct programs with insufficient evidence. Integer cases use unbounded arithmetic rather than finite lookup tables. We retain separate trust-eligibility and effect-authorization checks, and model lost acknowledgments without assuming a cross-network atomic transaction. The contribution is a change-aware, residual-producing evidence interface, not a new proof logic. The experiments do not establish native-code verification, production enforcement, or benefits on industrial tasks.
\end{abstract}

\section{Introduction}
A code-generating agent can now also generate contracts, invariants and proofs. Anthropic's Rattle research preview couples a Rust-like language with AnTT proof checking; Google DeepMind's AlphaProof Code combines agents with reviewed Lean specifications for machine-code verification \cite{rattle,alphacode}. These developments make a distinction operationally urgent: a successful local verification establishes a statement under assumptions, not necessarily the requirement that motivated the task.

Consider a withdrawal operation on balance $b$ and amount $w$. The requirement is to subtract $w$ when $0\leq w\leq b$ and otherwise deny the request without changing the balance. A faulty implementation always subtracts. It nevertheless satisfies the contract ``if $0\leq w\leq b$, return $b-w$.'' Strengthening a precondition can therefore improve a verification score while excluding exactly the inputs on which the implementation is wrong. A second failure is equally important: a correct implementation accompanied only by ``the result is an integer'' does not provide sufficient evidence for the withdrawal requirement. Neither problem is solved by an authentic signature on a green verdict.

This observation is not new. Contract theories formalize assumptions and guarantees, and Spec-Harness evaluates and improves the behavioral adequacy of verifier-accepted specifications \cite{contracts,veriact}. The question addressed here is narrower: \emph{what should an engineering consumer do with multiple authentic, individually checked, conditional certificates when deciding whether they justify an approved operating domain, whether they can be reused after a change, and whether their result can enter an action-authorization path?}

We propose \emph{Residual Proof Admission} (\RPA). It normalizes accepted certificates into a common, version-bound observation model, intersects their guarantees only where their guards apply, and computes the bad outcomes that the combined evidence still permits. Its result is not just a Boolean. It distinguishes an unsupported requirement, an inconsistent certificate set, and an adequate certificate set. The residual is a concrete obligation for further proof or implementation repair. An agent is not allowed to eliminate that obligation by silently shrinking the approved domain.

The contribution has three parts. First, a certificate-relative admission procedure returns residual countermodels and inconsistency diagnostics instead of an undifferentiated green verdict. Second, an exclusion-support characterization identifies exactly which certificate withdrawals reopen an obligation, while preserving the distinction between semantic proof reuse, current trust and current authority. Third, finite-oracle experiments and an expression-level SMT prototype exercise these rules, including a real resource-limit outcome. Five propositions delimit the mathematical claims. The experiments are author-constructed and do not constitute an industrial or independently labeled evaluation.

The contribution is a \emph{version-bound residual admission and revalidation interface}, not a new verification calculus. It combines conditional proof meaning, an approved operating domain, withdrawal sensitivity and separate mutable authority. The next section identifies the established mechanisms it reuses.

\section{Closest Prior Work and Scope}
\subsection{Conditional proofs and specification adequacy}
Proof-carrying code established consumer-side checking of producer-supplied safety evidence \cite{necula}. CompCert addresses preservation of modeled program behavior through compilation \cite{leroy}. These are different links: checking a theorem about source or intermediate code does not, without a justified connection, establish the same claim about a materialized executable. Verus and Dafny further illustrate that useful verification can extend established programming ecosystems rather than require an entirely new agent language \cite{verus,dafny}.

Contract-based design supplies established notions of assumption, guarantee, consistency and refinement \cite{contracts}. \RPA's set operations are grounded in that tradition. Conditional model checking passes verified portions of a state space between verifiers so that subsequent tools can focus on the remainder \cite{cmc}. We therefore do not claim residual verification or proof reuse as new. Our residual concerns \emph{consumer-approved input--outcome requirements}, with explicit identity, trust and authorization boundaries, rather than a new algorithm for exploring program paths.

Spec-Harness is the closest precedent for the adequacy problem. Its October 2026 revision uses symbolic checks of concrete input/output pairs and mutations, separates precondition and postcondition quality, and supplies feedback during specification synthesis \cite{veriact}. \RPA{} therefore does not claim that actionable adequacy feedback is new. Its narrower question starts with an independently accepted formal requirement: what does a set of conditional certificates entail over that domain, and which withdrawals remove that entailment? It neither infers the correct requirement from code nor replaces review of the natural-language-to-formal mapping. The different experimental setups do not support a performance comparison.

Dependency-sensitive reasoning also has substantial prior art. Assumption-based truth maintenance tracks supporting environments \cite{atms}; inductive validity cores identify model elements sufficient for safety proofs and support regression and robustness analysis \cite{ivc}. Our exclusion supports are not a new justification or cut-set algorithm. They are a direct characterization at the normalized-certificate boundary, indexed by forbidden input--outcome pairs, with explicit scope identity and common-cause trust withdrawal.

Rattle is especially informative because its documented trust boundary includes the front end, AnTT, semantics, machine model, build system and bootstrap. Foreign contracts may enter as axioms, and allowed resource exhaustion can leave progress unestablished \cite{rattlethreat}. AlphaProof Code likewise does not eliminate specification review \cite{alphacode}. We use these systems to motivate faithful proof-scope recording, not to assert that this paper has reproduced their toolchains or demonstrations.

\subsection{Authorization and lifecycle assurance}
Proof-carrying authentication already attaches logical proofs to access requests \cite{pca}. The proof-carrying file system of Morgenstern, Garg and Pfenning goes further: revocable and use-once certificates require state-sensitive online checks, including consumption \cite{pcfs}. Thus, a claim that proofs need current authorization is not itself novel. Cedar provides another precedent for mathematically specified authorization and an independently engineered implementation \cite{cedar}.

Continuous assurance connects formal verification, assurance cases and evolving systems \cite{continuous}. Proof-or-Stop and DEMM respectively emphasize evidence-gated lifecycle transitions and property-level decision-evidence sufficiency \cite{proofstop,demm}. Here a \emph{program proof} means a checked semantic assertion, whereas a \emph{gate record} is operational evidence about a transition. We retain that distinction. For remote effects, durable request identity and replay handling have established systems precedents, including RIFL \cite{rifl}.

Table~\ref{tab:position} summarizes the boundary: \RPA{} consumes existing proof and authorization mechanisms rather than replacing them.

\begin{table}[t]
\caption{Prior mechanisms and the narrower contribution here.}
\label{tab:position}
\centering\footnotesize
\begin{tabularx}{\columnwidth}{@{}p{0.29\columnwidth}X@{}}
\toprule
Precedent & Boundary addressed by \RPA\\
\midrule
Contract theory & Operational residual record for an approved domain and exact proof subject, not a new contract algebra.\\
Conditional model checking & Consumer requirement residuals, not a new verifier or state-space exploration method.\\
Spec-Harness & Exact entailment against a fixed formal requirement, not specification scoring from program-derived tests.\\
Truth maintenance / IVCs & Exclusion supports at the certificate interface, not a new minimal-core algorithm.\\
PCA / use-once certificates & Separate semantic adequacy from current authority; do not turn proof reuse into approval reuse.\\
Continuous assurance & An executable residual interface inside an existing lifecycle, not lifecycle assurance invented anew.\\
RIFL / durable requests & A bounded model of the deployment boundary, not a new exactly-once protocol.\\
\bottomrule
\end{tabularx}
\end{table}

\section{Trust Model and Formal Objects}
\subsection{Control plane and candidate producer}
The candidate producer may propose code, proof terms, contracts, test results and metadata. It may be mistaken or attempt to obtain a pass through weak guarantees, restrictive assumptions, stale output or artifact substitution. It may not choose the accepted requirements, proof-source capabilities, authority resolver or current policy used to evaluate its own output. Repository text, retrieved documents, tool descriptions and agent messages are data, not permission.

The accepted control plane supplies an immutable requirement baseline, approved domain and formal observation relation, risk and evidence policies, authentic certificate provenance, and current authority. The proof checker and its trusted computing base remain explicit assumptions. \RPA{} cannot repair an unsound checker, authenticate a fabricated record by parsing it, or establish that a machine model matches physical hardware. A signature protects identity and integrity under its trust model, not semantic truth. A compromised trusted control plane or remote effect provider is outside the claims below.

\subsection{Operating domain and outcome semantics}
Let $X$ be input states, including relevant environmental conditions, and let $Y$ be observable outcomes. A requirement baseline approves a nonempty operating domain $D\subseteq X$ and, for each $x\in D$, a set $R_x\subseteq Y$ of permitted outcomes. The producer may propose changes to these objects but cannot activate them in its own verification loop.

The modeled behavior of a fixed subject $s$ is a relation $F_s:X\to 2^Y$, nonempty on $D$. This nonemptiness is a modeling obligation, not an assumption that all executions terminate successfully. Aborts and divergence must be included as outcomes when they are possible and material to the requirement. A partial-correctness theorem that constrains only normal returns does not exclude an abort or divergent outcome. Omitting these outcomes would make the model, rather than the implementation, artificially safe. Timing, side channels and hyperproperties require suitable observations or richer models; the finite examples below do not claim to cover them.

A proof scope is
\begin{equation}
 \sigma=(h_s,h_m,h_o),
 \label{eq:scope}
\end{equation}
where $h_s$ identifies the exact subject, $h_m$ the semantics/model, and $h_o$ the observation mapping. Hashes are shorthand for immutable, authenticated identities, not evidence that the identified object is correct. Certificates about different scopes cannot be combined merely because their names match. A justified refinement or observation-translation artifact is required first.

An accepted certificate is $e_i=(\sigma,A_i,G_i,\tau_i)$, where $A_i\subseteq X$ is its applicability guard, $G_i(x)\subseteq Y$ its guarantee, and $\tau_i$ records proof identity, checker, configuration, libraries, axioms and trust dependencies. Its semantic interpretation is
\begin{equation}
 x\in A_i\ \Longrightarrow\ F_s(x)\subseteq G_i(x).
 \label{eq:certificate}
\end{equation}
Admission of $e_i$ as a certificate must establish this conditional interpretation under the recorded trusted base. A Boolean success flag alone cannot populate $A_i$ or $G_i$ soundly. Generic JSON parsing is not a theorem-to-contract translator.

\subsection{Three judgments, not one}
We distinguish \emph{checked}, \emph{adequate} and \emph{authorized}. A certificate is checked under its tool semantics and assumptions. A set of accepted certificates is adequate for $(D,R)$ when it rules out every disallowed outcome without relying on an empty behavior set. An action is authorized only when the current identity, policy, scope and effect rules permit it. None of these judgments implies the next without additional premises.

Trusted source profiles limit which properties a tool may establish. An IR-only checker cannot claim a binary theorem, an LLM review cannot claim mathematical validity, and a mathematical proof cannot establish human approval. Overclaims are rejected, not silently truncated to the allowed subset. Unknown checker configuration, unresolved critical dependencies or an unsupported observation translation produce an incomplete or rejected evidence route, never an implicit pass.

\section{Residual Proof Admission}
\subsection{Envelope, inconsistency and residual}
Identify each accepted certificate with its immutable index in a finite, scope-aligned set $E$. Define the evidence envelope
\begin{equation}
 K_E(x)=\bigcap_{i:\,x\in A_i}G_i(x),
 \qquad \bigcap\emptyset=Y.
 \label{eq:envelope}
\end{equation}
No applicable certificate means unconstrained outcomes, not an empty set. This convention prevents uncovered inputs from becoming vacuously verified. Guarantees are intersected because sound evidence about one subject must hold simultaneously; alternative implementations require separate subjects, not an intersection. Entailment and compatibility below are restricted to $D$; authenticity and soundness of the entire certificate remain prerequisites.

Define two outputs:
\begin{align}
 V_E(D)&=\{x\in D:K_E(x)=\emptyset\},\label{eq:vacuity}\\
 B_E(D,R)&=\{(x,y):x\in D,\ y\in K_E(x)\setminus R_x\}.
 \label{eq:residual}
\end{align}
$V_E$ is an explicit inconsistency diagnostic. It may reveal incompatible translations, conflicting certificates or an invalid totalized model. It is not a general decision procedure for the consistency of arbitrary logical axioms. $B_E$ is the set of bad outcomes \emph{not excluded by the supplied evidence}. Its elements are possible countermodels, not necessarily actual implementation bugs.

\begin{definition}[Certificate-relative adequacy]
\begin{align}
 \Adeq(E,D,R)\iff{}& D\ne\emptyset\ \land\ V_E(D)=\emptyset\nonumber\\
 &\land\ B_E(D,R)=\emptyset.
 \label{eq:adequacy}
\end{align}
\end{definition}
An empty approved domain is rejected by this engineering convention. If a deliberately trivial requirement permits all outcomes, no certificate is needed to establish that trivial property; the residual can be empty even on an unconstrained input. The surrounding policy may still mandate particular evidence. Semantic sufficiency and evidence-process requirements remain separate.

\begin{proposition}[Relative soundness]\label{prop:sound}
If every accepted certificate satisfies~\eqref{eq:certificate}, all scopes agree, $F_s(x)\ne\emptyset$ on $D$, and \eqref{eq:adequacy} holds, then $F_s(x)\subseteq R_x$ for every $x\in D$.
\end{proposition}
\begin{IEEEproof}
For each applicable certificate, $F_s(x)\subseteq G_i(x)$. Thus $F_s(x)\subseteq K_E(x)$; if none applies, the inclusion in $Y$ still holds. An empty residual implies $K_E(x)\subseteq R_x$. Transitivity gives the result. The conclusion is relative to the accepted formal requirement, checker soundness and observation model, not to unformalized user intent.
\end{IEEEproof}

\begin{proposition}[Countermodel completeness in the relational abstraction]\label{prop:countermodel}
Suppose $V_E(D)=\emptyset$. If $B_E(D,R)\ne\emptyset$, there is a nonempty-valued relation on $D$ satisfying all supplied conditional certificates but violating the requirement. Hence the requirement is not entailed by those certificates alone.
\end{proposition}
\begin{IEEEproof}
Use the relation $F(x)=K_E(x)$ on $D$. It is nonempty by hypothesis and is contained in every applicable $G_i(x)$. Any $(x,y)\in B_E$ belongs to this relation but not to the required relation. The witness need not be realizable by a particular implementation language: completeness is with respect to the stated relational abstraction.
\end{IEEEproof}

Rejection can therefore mean ``the evidence permits a countermodel,'' even when the actual program is correct. Conversely, an empty $V_E$ cannot rescue false checker premises; acceptance of the checking route and assumptions remains essential.

\subsection{Worked example: a proof that excludes the defect}
Let $D=\{(b,w):0\leq b\leq3,\ 0\leq w\leq4\}$ and let the requirement return $(\text{allow},b-w)$ when $w\leq b$, otherwise $(\text{deny},b)$. A checked certificate with guard $A_1=\{w\leq b\}$ and the correct valid-input guarantee leaves invalid inputs unconstrained. For example,
\[
 x=(0,1),\qquad y=(\text{allow},-1)
\]
is in $B_E$: nothing in that certificate excludes the bad result. The faulty always-subtract program realizes this witness, but the residual exists even before the consumer inspects that code.

A second certificate with guard $A_2=\{w>b\}$ and guarantee $(\text{deny},b)$ closes the gap for a correct implementation. Both guards are retained. The consumer does not pretend the first certificate was unconditional. If the second certificate is withdrawn because its checking dependency is no longer trusted, the invalid-input residual reopens while the first certificate remains usable.

Multiple guarantees can also cooperate at the same input. If $Y=\{0,1,2\}$, one certificate guarantees $\{0,1\}$ and another $\{0,2\}$. Together they establish $\{0\}$, although neither alone does. Replacing the second guarantee by $\{2\}$ makes the intersection empty. That is a conflict, not a proof of every requirement.

\subsection{Residual-guided repair}
\begin{proposition}[Exact residual closure]\label{prop:closure}
Assume $D\ne\emptyset$ and let $K'$ be a refined envelope with $K'(x)\subseteq K_E(x)$ on $D$. The refined evidence is adequate exactly when every $K'(x)$ is nonempty and its graph contains no pair from $B_E(D,R)$.
\end{proposition}
\begin{IEEEproof}
Since $K'\subseteq K_E$, any disallowed outcome in $K'$ already belongs to $B_E$. Eliminating all such pairs is equivalent to $K'(x)\subseteq R_x$ on $D$. Together with nonemptiness, this is~\eqref{eq:adequacy}.
\end{IEEEproof}

The residual therefore gives a precise proof-acquisition target. It does not imply a cheapest proof, a smallest test suite or an automatically discoverable lemma. A candidate may discharge the residual by a sound stronger guarantee or a complementary guard. If the actual program produces a residual witness, honest proof strengthening cannot remove it: implementation repair or an explicitly approved requirement change is necessary. A test confirming one desired output does not exclude every residual outcome unless the model is genuinely finite and exhaustively evaluated.

\subsection{Algorithm and symbolic implementation boundary}
The finite implementation stores each guarantee row as a bit set. For each input it begins with all outcomes, intersects guarantees whose guards hold, flags an empty result, and computes the difference from $R_x$. With $n$ inputs, $m$ outcomes, $k$ certificates and machine word width $w$, a direct bit-set implementation takes $O(nk\lceil m/w\rceil)$ time and $O(n\lceil m/w\rceil)$ working storage, excluding output size. The reference code prioritizes clarity over optimized storage.

For symbolic domains, the same definition induces two logically separate queries:
\begin{align}
 Q_B&=\exists x,y.\;D(x)\land K_E(x,y)\land\neg R(x,y),\label{eq:symbolic}\\
 Q_V&=\exists x.\;D(x)\land\forall y.\;\neg K_E(x,y).\label{eq:feasible}
\end{align}
Adequacy requires a satisfiable $D$ and unsatisfiable $Q_B$ and $Q_V$. A solver's inability to find a counterexample is not the same as an unsatisfiability result. A timeout, unsupported theory or resource limit remains unknown. Feasibility may be harder to establish than residual emptiness; the two results are retained separately. An accepted totalized-subject argument can supply feasibility instead, but a consumer must not silently assume it.

We implement this route for authored integer/Boolean SMT-LIB expressions using Z3 \cite{z3}. Before admission, each certificate is checked by refuting $A_i(x)\land P_s(x,y)\land\neg G_i(x,y)$, where $P_s$ is the expression-level program relation. A satisfiable query rejects that certificate. This prototype exercises a real solver and its inconclusive outcome; it is not a Rattle, Lean or source-to-binary adapter. Z3, the SMT encoding and the C-API bridge remain trusted. No independently checked UNSAT certificate is claimed.

\section{Change, Reuse and Version-Bound Admission}
\subsection{A residual certificate}
A usable admission record binds more than a theorem name. We propose one optional proof payload in an existing evidence item. It identifies $(\sigma,D,R,E)$, the accepted interpretation/mapping, the residual computation, and the trusted dependency closure. The envelope and residual may be stored as finite tables, symbolic predicates or immutable references; their encoding and checker must be explicit.

\begin{table}[t]
\caption{Minimum information in a version-bound residual record.}
\label{tab:record}
\centering\footnotesize
\begin{tabularx}{\columnwidth}{@{}p{0.31\columnwidth}X@{}}
\toprule
Binding & Purpose\\
\midrule
Subject, semantics, observation & Prevent cross-program and cross-model composition.\\
Approved domain and requirement & Prevent a producer from hiding failures in a narrower domain.\\
Certificate IDs, guards, guarantees & Preserve the conditional meaning of successful checks.\\
Checker, axioms, dependencies & Expose the trusted base and current reuse conditions.\\
Envelope, $V_E$, $B_E$ & Distinguish sufficient, inconsistent and insufficient evidence.\\
Requirement mapping and review & Record who accepted the formal interpretation.\\
Current policy and target scope & Connect adequate evidence to a separate authorization request.\\
\bottomrule
\end{tabularx}
\end{table}

A residual record is neither a human approval nor a universal proof object. It is a reproducible interpretation of already accepted proof evidence. Unknown dependency coverage blocks automatic reuse. An evidence producer cannot supply its own source profile or silently reinterpret historical certificates under changed semantics.

\subsection{Semantic reuse without authority reuse}
\begin{proposition}[Monotone requirement transport]\label{prop:transport}
If $\Adeq(E,D,R)$ holds, $\sigma$ and the accepted certificate meanings are unchanged, $\emptyset\ne D'\subseteq D$, and $R_x\subseteq R'_x$ for every $x\in D'$, then $\Adeq(E,D',R')$ holds.
\end{proposition}
\begin{IEEEproof}
The envelope is unchanged and remains nonempty on the restricted domain. Its previous containment in $R_x$ implies containment in the larger $R'_x$. Thus neither an inconsistency nor a bad pair appears on $D'$.
\end{IEEEproof}

This proposition permits reuse of a semantic proof under an \emph{approved} domain restriction or requirement weakening. It does not authorize either change. The new requirement baseline and affected action still require current approval. Strengthening $R$ or expanding $D$ requires recomputing residuals; it does not necessarily require discarding all old certificates. In particular, certificates may already cover inputs outside the old approved domain.

Evidence withdrawal is similarly explicit. Removing a certificate can enlarge $K_E$, reopening only the corresponding residuals. Retained evidence does not need to be relabeled as failed. Adding consistent, sound evidence narrows the envelope; adding incompatible evidence produces $V_E$ and blocks adequacy. This supports a precise revalidation question: \emph{which claims have become unestablished under the currently accepted evidence set?}

Three identities must not be conflated. The proof-generation model is a producer; the proof checker and semantics determine the accepted theorem; the release policy determines current authority. Changing a generation model alone need not invalidate an unchanged deterministic proof. It can affect process, provenance or independence claims. Changing the subject or semantics invalidates direct scope alignment unless an accepted transfer argument exists. A newly disallowed axiom or checker version changes trust eligibility even if the historical derivation remains mathematically unchanged.

\subsection{Exact sensitivity to withdrawn evidence}
For each pair define its \emph{exclusion support}:
\begin{equation}
 S_E(x,y)=\{i\in E:x\in A_i\ \land\ y\notin G_i(x)\}.
 \label{eq:support}
\end{equation}
An outcome is permitted by the envelope exactly when no retained certificate excludes it. Consequently, for a withdrawn set $W\subseteq E$,
\begin{equation}
 B_{E\setminus W}(D,R)=
 \{(x,y):x\in D,\ y\notin R_x,\ S_E(x,y)\subseteq W\}.
 \label{eq:withdrawal}
\end{equation}
The equality is relative to unchanged certificate meanings and observation scope. A changed implementation cannot be analyzed as mere certificate withdrawal without a separate transfer argument.

\begin{proposition}[Minimal withdrawal cuts]\label{prop:cuts}
Assume $\Adeq(E,D,R)$ and unchanged $D,R,\sigma$. Adequacy is lost after withdrawing $W$ exactly when $W$ contains an exclusion support of a forbidden pair. The inclusion-minimal nonempty supports $S_E(x,y)$, for $x\in D$ and $y\notin R_x$, are exactly the minimal withdrawal sets that lose adequacy.
\end{proposition}
\begin{IEEEproof}
Removing certificates only enlarges $K_E$, so an initially nonempty envelope stays nonempty. For any forbidden pair, it reenters the envelope precisely when every excluding certificate was withdrawn, giving~\eqref{eq:withdrawal}. All such supports are nonempty because the initial evidence is adequate. Thus every failing withdrawal contains a support. A minimal failing withdrawal must equal an inclusion-minimal support, and every such support is failing while each proper subset is not.
\end{IEEEproof}

Here \emph{minimal} means set inclusion, not least cardinality or cheapest repair. If no forbidden pair exists, there is no semantic withdrawal cut; process policy may still require evidence. This result identifies loss of entailment, not the creation of a software defect. It does not claim a new fault-tree or minimal-core theory \cite{atms,ivc}.

For example, complementary valid-input and invalid-input certificates each form a singleton cut: withdrawing either reopens its branch. Two redundant full certificates instead form one two-certificate cut. That is not independent assurance. If both depend on checker $t$, withdrawing trust in $t$ invalidates both. With authenticated, complete dependency sets $\Delta_i$, the affected set is
\begin{equation}
 W(T)=\{i:\Delta_i\cap T\ne\emptyset\},
 \label{eq:dependency}
\end{equation}
for withdrawn trust dependencies $T$. An unknown dependency closure is unresolved, never an empty $W(T)$.

The finite prototype stores supports and reconstructs the envelope for a retained certificate set without rerunning the certificate checks. It compares this result with full recomputation and an implementation-enumerating oracle. The index is bound to the exact certificate meanings and scope; a cached cut set additionally binds $D$ and $R$. Storage can be $O(|X||Y||E|)$ bits, and enumeration is not a scaling solution for large models. No speedup or token saving is claimed. Sparse representations and symbolic support discovery remain future work.

\subsection{No silent cross-tool translation}
A Lean theorem and a Rattle verdict can contribute only after an adapter establishes a common subject and observation interpretation. A source-level contract cannot simply be intersected with a binary-level theorem. Refinement evidence must preserve the property being claimed, and a bounded result retains its bounds. For SMT-backed verification, solver configuration and trusted external declarations belong to the record. For physical hardware, a simulated outcome relation is not automatically a relation over real electrical behavior.

An adapter must parse actual outputs, resolve immutable dependencies, validate scope and translate only supported statements. Unsupported translation yields unknown. The finite evaluator assumes accepted normalized relations; the SMT prototype checks authored expressions. Neither verifies normalization from an external programming language. That remains an explicit obligation for each future adapter.

\section{From Adequacy to a Protected Effect}
\subsection{Authorization binds the whole decision context}
Let the current context identifier be
\begin{equation}
 c=H(h_B,h_D,h_R,h_\sigma,h_E,h_P,a,u,t),
 \label{eq:context}
\end{equation}
where the terms bind the baseline, approved domain and requirement, proof scope, evidence/trust manifest, policy, action, resource and target conditions. A reviewed context is not permission to execute a different one. Authentication, current role and delegation, separation of duties, revocation, expiry and relevant non-proof evidence remain required under policy. An adequate formal property may be one contribution to this decision, never an override of a failing required test or intended-use validation.

Existing proof-carrying authorization already demonstrates why changing state and use-once credentials cannot be handled by offline proof checking alone \cite{pca,pcfs}. We adopt that boundary. In particular, Proposition~\ref{prop:transport} cannot reauthorize an old approval when the requirement digest changes. Semantic transport is checked independently of exact approval binding.

\subsection{A non-atomic effect protocol}
Local approval consumption is not atomic with a remote deployment, publication or device action. A defensible adapter uses the following sequence. It reserves authority for an immutable payload and request key, durably records the intent, sends the request to a protected principal, and waits for a receipt. The provider conditionally checks the relevant current target version and durably deduplicates the key together with the effect. A duplicate request returns the original receipt. If the response is lost, the coordinator records \emph{uncertain}, queries by the same key and reconciles; it does not reset the approval and try a fresh key. This uses established durable-request principles \cite{rifl}.

\begin{figure}[t]
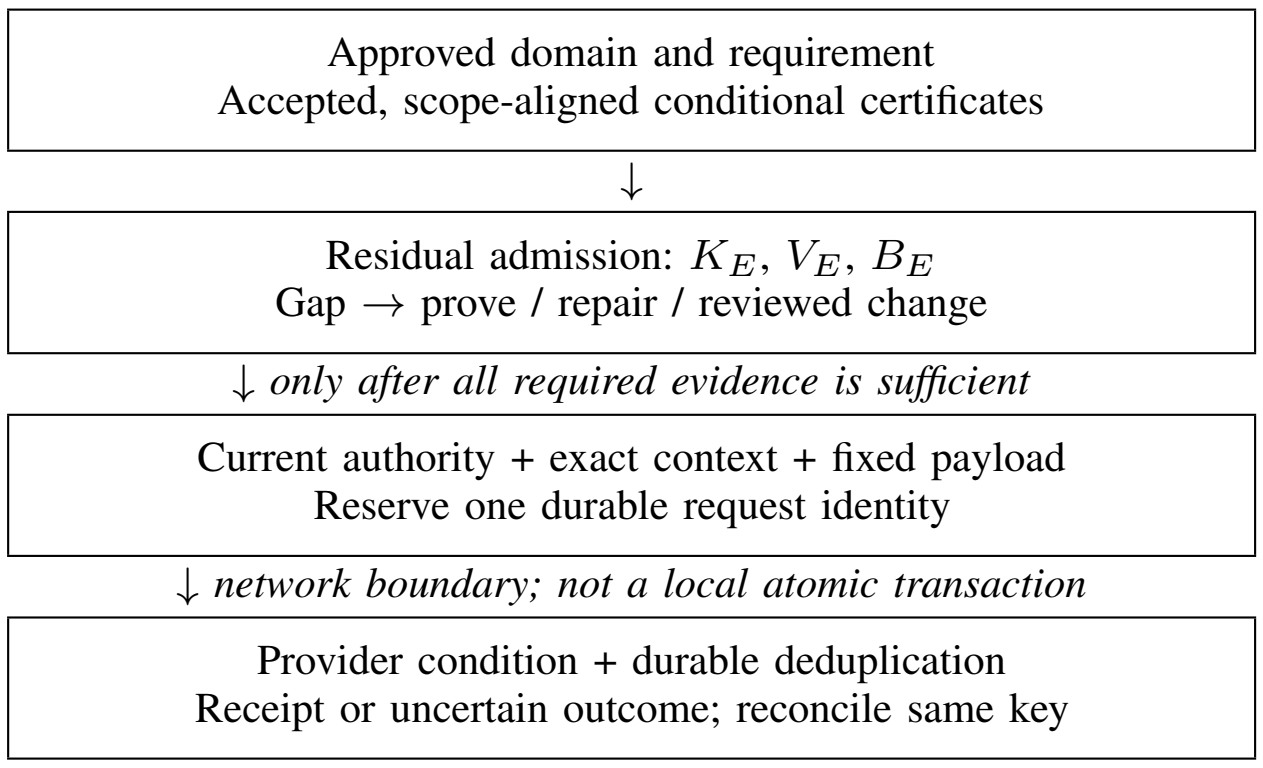

\centering\footnotesize
\setlength{\fboxsep}{5pt}
\fbox{\parbox{0.89\columnwidth}{\centering Approved domain and requirement\\Accepted, scope-aligned conditional certificates}}\\[2pt]
$\downarrow$\\[2pt]
\fbox{\parbox{0.89\columnwidth}{\centering Residual admission: $K_E$, $V_E$, $B_E$\\Gap $\rightarrow$ prove / repair / reviewed change}}\\[2pt]
$\downarrow$\ \textit{only after all required evidence is sufficient}\\[2pt]
\fbox{\parbox{0.89\columnwidth}{\centering Current authority + exact context + fixed payload\\Reserve one durable request identity}}\\[2pt]
$\downarrow$\ \textit{network boundary; not a local atomic transaction}\\[2pt]
\fbox{\parbox{0.89\columnwidth}{\centering Provider condition + durable deduplication\\Receipt or uncertain outcome; reconcile same key}}
\caption{Proof adequacy and effect authority remain distinct. The finite artifact checks the residual layer and a bounded abstraction of the remote boundary.}
\label{fig:flow}
\end{figure}

A new effect must match the authorized context at the provider's linearization point, and one approval/request identity may cause at most one effect. Returning an old receipt is not a new effect. A local pre-send check cannot prevent later target drift without a provider-side condition.

This is not a universal exactly-once guarantee. It depends on durable provider-side deduplication, sufficient retention of request identities, payload binding, an enforceable condition and an exclusively authorized effect route. Unknown outcomes require recovery, not optimistic success or failure. A firmware flasher or fabrication endpoint lacking these semantics needs a different, explicitly justified adapter or a manual boundary. No claim is made that arbitrary hardware effects can be made idempotent by hashing a file.

\section{Executable Evaluation}
\subsection{Research questions and artifact boundaries}
The evaluation addresses six questions: (Q1) finite semantic agreement; (Q2) the effect of omitted guards, feasibility or universal quantification; (Q3) verifier-passing contracts with requirement violations; (Q4) exact withdrawal sensitivity; (Q5) symbolic admission with a real SMT solver; and (Q6) remote effects under lost acknowledgments. These are semantic and implementation experiments, not a study of LLM task performance.

The finite artifact uses Python 3.11 or later and its standard library; the symbolic pilot additionally loads Z3 4.13.3 through its C API. The oracle enumerates implementations rather than calling \RPA. The same authoring process produced the algorithm, oracle and cases; implementation independence is not external researcher independence. All reported counts were recomputed from the supplied code; no result-file inspection is counted as a rerun. We did not run Rattle, AlphaProof Code, Lean, Verus or the Agile-V runtime. The propositions have written proofs but have not been mechanized in a proof assistant.

\subsection{Q1: exhaustive finite semantic agreement}
The first experiment has three inputs and two outcomes. It enumerates all seven nonempty operating domains, eight guards, 64 guarantee relations and 64 requirement relations: $7\cdot8\cdot64\cdot64=229{,}376$ configurations. For each configuration, the oracle separately enumerates all eight deterministic functions from inputs to outcomes, retains those satisfying the conditional certificate on $D$, and accepts exactly when at least one such function exists and every retained function satisfies the requirement on $D$.

A second experiment tests composition directly. There are two inputs, two outcomes, three nonempty domains, 64 possible certificates and 16 requirement relations. Every ordered pair of certificates is considered, producing $3\cdot64^2\cdot16=196{,}608$ configurations. The oracle enumerates all four deterministic implementations and independently filters them against both guards and guarantees. Off-guard guarantee entries produce representational duplicates; counts are not counts of semantically unique contracts.

\begin{table}[t]
\caption{Independent finite-oracle agreement.}
\label{tab:oracle}
\centering\small
\begin{tabular}{@{}lrrr@{}}
\toprule
Corpus & Configurations & Oracle admits & Mismatches\\
\midrule
Single certificate & 229,376 & 36,153 & 0\\
Two certificates & 196,608 & 40,089 & 0\\
\midrule
Total & 425,984 & 76,242 & 0\\
\bottomrule
\end{tabular}
\end{table}

Table~\ref{tab:oracle} is an exhaustive check on these finite universes. It is not a sample of production defects. The single-certificate corpus contains 46,144 configurations with no compatible implementation on $D$; the two-certificate corpus contains 65,008. These deliberately inconsistent cases test malformed or unsound normalization. They are not claimed to be outputs of a sound checker for a totalized subject. Agreement does not validate the approved requirement, a real proof parser or the unbounded implementation.

\subsection{Q2: ablations identify semantic omissions}
Three deliberately weakened decisions are tested on the 229,376-case corpus. \emph{Erase guards} treats guarantees as unconditional. \emph{Omit nonemptiness} accepts empty intersections as if vacuous containment were adequate. \emph{Existential} requires a permitted outcome to remain possible but does not require every remaining outcome to be permitted. The oracle is unchanged.

\begin{table}[t]
\caption{Ablations against the finite implementation oracle.}
\label{tab:ablation}
\centering\small
\begin{tabular}{@{}lrr@{}}
\toprule
Decision procedure & Unsupported admits & Unnecessary rejects\\
\midrule
\RPA{} & 0 & 0\\
Erase guards & 10,088 & 4,921\\
Omit nonemptiness & 22,204 & 0\\
Existential outcome & 63,730 & 0\\
\bottomrule
\end{tabular}
\end{table}

These are ablations, not competitor implementations or attack-likelihood estimates. For example, existential admission accepts an envelope $\{0,1\}$ against requirement $\{0\}$: a good possibility does not exclude a bad one. The artifact records first counterexamples and compatible implementations.

\subsection{Q3: concrete verifier-passing contracts}
We construct five finite program families with explicit intended behavior: withdrawal (20 inputs), revoked/tenant-aware access (8), a saturating three-bit counter (8), index bounds (16), and a fault-sensitive actuator (10). Each has five variants: correct code with a full certificate; correct code with complementary conditional certificates; correct code with a weak no-abort certificate; buggy code whose certificate guard excludes its failures; and buggy code with a weak no-abort certificate. Three additional resource cases distinguish actual abort, merely permitted abort and a fully supported total result.

Every certificate is exhaustively checked against its concrete lookup-table program over its declared guard. This is a finite semantic check, not a claimed theorem about an unbounded banking, security or control system. Requirements are separately evaluated over the complete approved domain. We know the expected behavior by construction; no independent labeler or realistic task distribution is claimed.

\begin{table}[t]
\caption{All 28 case-level contract verdicts pass; adequacy differs.}
\label{tab:programs}
\centering\small
\begin{tabular}{@{}lrrr@{}}
\toprule
Case class & Cases & Violations & Admits\\
\midrule
Correct, full & 5 & 0 & 5\\
Correct, split & 5 & 0 & 5\\
Correct, weak & 5 & 0 & 0\\
Bug excluded by guard & 5 & 5 & 0\\
Bug, weak guarantee & 5 & 5 & 0\\
Actual abort permitted & 1 & 1 & 0\\
Abort allowed, not realized & 1 & 0 & 0\\
Total result supported & 1 & 0 & 1\\
\midrule
Total & 28 & 11 & 11\\
\bottomrule
\end{tabular}
\end{table}

A verdict-only policy accepts all 28 cases, including all 11 actual violations. \RPA{} accepts 11 supported correct cases and rejects all 11 violations. It also rejects six correct programs whose certificates leave bad outcomes possible. These six are not hidden as software errors: they are genuine evidence insufficiency under the certificate-relative question. A consumer seeking higher acceptance must obtain stronger evidence, not equate correctness discovered by some other means with sufficiency of the supplied certificate.

The selected families demonstrate the phenomenon, not its prevalence or superiority to Spec-Harness or a full verification framework.

\subsection{Q4: exhaustive withdrawal and cut checks}
We extend the two-certificate universe of Q1 by every retained subset: four possibilities per configuration, for 786,432 withdrawal configurations. The support index is compared with both direct envelope recomputation and the independent function-enumerating oracle. There are zero mismatches; 161,049 resulting configurations are adequate. These are related configurations, not independent samples.

Among the 40,089 initially adequate configurations, all four withdrawals produce 160,356 tests of Proposition~\ref{prop:cuts}. The minimal-support characterization predicts all 26,616 losses of adequacy with no disagreements. A separate common-cause example withdraws one checker dependency shared by two otherwise redundant certificates and correctly reopens the obligation. Unit tests cover three-certificate inclusion-minimal cuts, changed requirements, scope mismatch and unknown dependency coverage. The experiment evaluates exact finite semantics, not the reliability of a real dependency inventory.

\subsection{Q5: an expression-level symbolic pilot}
The SMT experiment has 23 constructed cases: 18 involve unbounded mathematical integers; five are Boolean-only authorization expressions. Four families---withdrawal, saturation, index bounds and revoked-credential access---each include correct/full, correct/split, correct/weak, faulty/guard-restricted and faulty/weak variants. Three resource cases include an explicit abort outcome. Programs, guards and guarantees are authored expressions in the artifact, not translations from a native language. This scope matters: integer correctness is not machine-word overflow correctness. The main-case program relations are total by construction; local contract validity alone would not establish that totality.

For each case, the runner checks domain existence, every local certificate, envelope feasibility, the residual query and the actual program/requirement relation. All 27 local certificate queries are unsatisfiable, corresponding to 23 passing case-level contract verdicts. The separate implementation query finds nine violating programs. \RPA{} admits nine supported correct cases, rejects all nine violations and reports five correct-but-insufficient cases. All 23 satisfiable assignments returned by the residual and actual-violation queries are re-evaluated by separate Python arithmetic/Boolean predicates. This checks concrete witnesses, not the solver's UNSAT reasoning.

\begin{table}[t]
\caption{Symbolic pilot: 23 cases with passing local checks.}
\label{tab:symbolic}
\centering\small
\begin{tabular}{@{}lrrr@{}}
\toprule
Case class & Cases & Violations & Admits\\
\midrule
Correct, full or split & 8 & 0 & 8\\
Correct, weak & 4 & 0 & 0\\
Faulty, restricted or weak & 8 & 8 & 0\\
Actual abort permitted & 1 & 1 & 0\\
Abort permitted, not realized & 1 & 0 & 0\\
Total result supported & 1 & 0 & 1\\
\midrule
Total & 23 & 9 & 9\\
\bottomrule
\end{tabular}
\end{table}

Four additional diagnostics exercise an empty domain, an inconsistent normalized envelope, a false local certificate and an actual Z3 resource-limit result. The latter is forced with a one-unit solver resource budget and remains \texttt{unknown}; it is not relabeled as an empty residual. A contradictory normalized envelope is a negative interface input, not a claim that a sound checker proved conflicting facts about one total subject. The runner executes 123 queries in total, exports each SMT-LIB input and raw response, and records the solver version and query digests. No unresolved query occurs in the 23 main cases; the resource-limit diagnostic is deliberately separate.

The pilot demonstrates quantified feasibility checks and unbounded arithmetic on a small, selected corpus. It does not validate theorem extraction from Rattle or another language, independently check Z3 proofs, or establish production effectiveness. The same solver checks local contracts and residual obligations, so correlated solver errors remain possible.

\subsection{Q6: remote effects under lost acknowledgment}
The transition model has two clients, one approval bound to epoch zero, at most one environment drift, two possible request keys, pending requests, provider-side completion records and an effect counter. Local phases are available, reserved, uncertain and confirmed. Sending a request and committing its remote effect are separate actions. A crash or timeout changes local knowledge without canceling an in-flight request. Provider commit branches into delivered and lost acknowledgments; reconciliation queries the original key.

The protected variant atomically checks the provider condition and deduplication record at a new remote commit. This atomicity is \emph{inside the provider}, not between the client database and network. Three ablations remove deduplication, omit the epoch check, or reset the approval/request key after an uncertain outcome. Breadth-first exploration stops expanding states after the first stale or duplicate-effect violation. Counts therefore describe safety-prefix exploration, not every continuation after failure. The payload and approval identity are fixed in this model; scope substitution is checked separately. The exact transition relation is included in \texttt{anc/experiments.py}.

\begin{table}[t]
\caption{Complete safety-prefix exploration of the bounded protocol.}
\label{tab:protocol}
\centering\small
\begin{tabular}{@{}lrrr@{}}
\toprule
Variant & States & Edges & Bad states\\
\midrule
Protected & 34 & 98 & 0\\
No deduplication & 40 & 106 & 6\\
No epoch guard & 40 & 106 & 6\\
Reset after uncertainty & 164 & 494 & 10\\
\bottomrule
\end{tabular}
\end{table}

A valid single effect and confirmation remain reachable in the protected model, excluding a trivial reject-all design. The no-epoch variant permits reserve, send, drift and commit. The no-deduplication variant permits two effects under the original key. The reset variant permits an old request to complete and a fresh-key retry to execute again. The artifact emits shortest counterexample traces, not just counts.

The protected safety invariant follows from the model's guards: every new effect checks epoch zero and inserts the original key in a durable provider record; no protected recovery transition clears that record or creates a replacement key. Thus a second new effect is refused. This is a written invariant argument and bounded exploration, not a formal refinement proof of a real API. Liveness, unbounded clients, identity compromise, retention expiry, multiple approvals and external side effects inside the provider are not modeled.

\subsection{Reproduction and threats to validity}
The artifact retains 12 integrity/reuse scenarios and now has 36 unit tests. From \texttt{anc/}, run \texttt{python experiments.py --check}, \texttt{python withdrawal\_experiment.py --check}, and \texttt{python symbolic\_experiment.py --check}, followed by \texttt{python -m unittest -v}. Each experiment recomputes its decisions rather than merely verifying a result-file hash. The symbolic path requires an installed Z3 shared library; absence is reported as not executed, never a pass. SMT inputs and outputs are included for direct replay. Solver model choices may differ across versions, so reproduction compares query identities and decision outcomes and validates witnesses, rather than demanding identical satisfying assignments. No model API or paid service is used.

The finite oracle is independently implemented but author-produced and based on the same formal definitions. The symbolic examples are selected to expose known failure classes, not sampled from industrial software. The withdrawal cases extend the same finite universe; adding their counts to Q1 would misleadingly suggest independent evidence. Exact enumeration and quantified feasibility can be expensive. We report no speedup, token reduction, reviewer-effort improvement, tool qualification or production security. The principal external-validity gap remains a reviewed language/compiler adapter that faithfully extracts conditional guarantees and binds them to the executable used at a protected effect boundary. A solver-checked expression model does not close that gap.

\section{A Small Agile-V Integration, Not Another Language}
Agile-V supplies an engineering lifecycle in which requirements, independent verification, evidence and accountable decisions are separate responsibilities \cite{agilev}. \RPA{} can be added as one optional formal-evidence payload and a checker adapter, not as a second lifecycle or a proliferation of mandatory roles. The accepted requirement domain and observation mapping belong with the frozen baseline. The requirement reviewer examines error branches, excluded inputs, progress assumptions and requirement-to-theorem coverage. Builders may change implementation and construct proofs; they may not weaken the accepted requirement or adopt a new trust assumption merely to close a proof goal.

During verification, the adapter records the exact statement, proof subject, checker configuration, assumptions and conditional guarantee. \RPA{} reports residual witnesses, inconsistency or an unresolved solver obligation; an invalid local certificate is refused before it can count. A dependency withdrawal reopens only claims whose required exclusions have lost support under the unchanged model. The existing evidence gate combines this result with applicable tests, security findings, physical measurements and intended-use evidence. The existing release authority binds the current decision and materialized payload. Changing the baseline requires the existing change process; semantic proof reuse is assessed separately. A repair handoff can contain a residual witness, its still-unexcluded property and immutable evidence references rather than a full transcript. It must preserve relevant assumptions and never replace the independent reviewer's evidence. Lower token use or faster repair is a hypothesis to measure, not a result of this study.

For Rattle, an experimental adapter should distinguish verified builds from development/unproved modes, record the target and MIR or binary scope, capture reported axioms, and reject stale output from a different invocation. The research tool's documented trusted-base limitations must remain attached to its evidence \cite{rattlethreat}. A Lean theorem needs a checked connection to the claimed program; Verus or Dafny source verification needs additional evidence for native compilation claims \cite{verus,dafny}. These are proposed integrations, not delivered adapters. Physical timing, electrical safety and hardware-in-the-loop outcomes remain separate evidence classes.

The next implementation step is not another language or mandatory skill. Bind one supported certificate format and the residual result into an existing evidence item, qualify its normalization against a pinned checker, and demonstrate one protected software transition. The finite and SMT prototypes supply reference semantics; neither should be advertised as a production adapter. A firmware application requires additional model-to-target and physical evidence. A new surface language is not required: a versioned typed payload and existing JSON/YAML infrastructure are sufficient for this experiment. A domain-specific syntax is justified only if it measurably improves authoring or analysis without obscuring semantics.

A further research task is to mechanize Propositions~\ref{prop:sound}--\ref{prop:cuts} and prove refinement of an implementation of \RPA{} to those definitions. Separate state-machine verification should cover reservations and uncertain effects. Neither a checked mathematical model nor differential testing alone verifies arbitrary Python adapters, checker binaries or production deployment services. Keeping that trusted boundary small is more important than labeling an entire framework ``formally verified.''

\section{Forecast and Evaluation Agenda}
\subsection{Competing providers: hypotheses, not roadmaps}
Anthropic's language/checker experiment and Google's Lean-based AlphaProof Code suggest different paths \cite{rattle,alphacode}. OpenAI's proof-search work and DeepSeek-Prover-V2 show relevant mathematical capabilities, not announced software-verification languages \cite{openai,deepseek}. Existing-language verification and policy languages remain alternatives \cite{verus,dafny,cedar}.

Table~\ref{tab:forecast} records forecasts dated 20 December 2026 with a deadline of 31 December 2028. ``Higher'' and ``moderate'' express uncalibrated comparative confidence, not probabilities. Only public, runnable releases or reproducible technical integrations count. A model announcement or a new prompt notation is insufficient. None of the forecasts is evidence for \RPA's soundness or novelty.

\begin{table*}[t]
\caption{Falsifiable provider forecasts through 31 December 2028.}
\label{tab:forecast}
\centering\small
\begin{tabularx}{\textwidth}{@{}p{0.04\textwidth}p{0.41\textwidth}X p{0.09\textwidth}@{}}
\toprule
ID & Hypothesis & Counting rule and falsifier & Confidence\\
\midrule
F1 & At least two of Google, OpenAI and DeepSeek publish new or materially extended agent-facing software-verification tools beyond their December 2026 baselines. & The release checks claims about executable software; mathematics-only proof generation does not count. Fewer than two providers falsifies F1. & Higher\\
F2 & At least one non-Anthropic LLM provider releases a proof-oriented executable language or materially new executable dialect. & Require public semantics, a compiler/interpreter and a runnable example. An SDK or integration is not a new language. Zero qualifying releases falsifies F2. & Moderate\\
F3 & At least two independent provider toolchains export checked statement, subject and toolchain identity in machine-readable proof metadata. & All three must be documented and exportable; an opaque in-process success flag does not count. Fewer than two falsifies F3. & Moderate\\
F4 & Verification integrations into existing languages outnumber entirely new executable-language families among qualifying provider releases. & Count distinct families, not versions; classify mixed families once by their primary mechanism. Equality or a larger new-language count falsifies F4. & Higher\\
\bottomrule
\end{tabularx}
\end{table*}

A neutral, optional interface is useful whether new languages or existing-language integrations dominate. Soundness defects, specification-review cost and adoption barriers could falsify the forecasts; mathematical capability does not reveal a provider's private roadmap.

\subsection{Next empirical study}
A next study should use real, pinned verification tools on components whose requirements are fixed before implementation. Compare verdict-only ingestion, state-bound ingestion without residual interpretation, and residual admission, while leaving the underlying proof tool and effort budget unchanged. Include legitimate contracts as well as over-restrictive preconditions, weak guarantees, aborted computations, inconsistent adapters, changed axioms, mismatched binaries and domain expansions. Ground-truth behavior and adequacy judgments should be reviewed independently, with disagreements retained.

Measure unsupported authorization, correct-but-insufficient rejection, residual closure effort, reusable certificate fraction, checking time and human interpretation effort. Do not mix proof correctness with operator approval or assign a zero cost to unsupported/time-out cases. An external replication should include one software component and one hardware-facing component whose empirical obligations cannot be replaced by proofs. This would test usefulness beyond the finite semantics demonstrated here.

\section{Conclusion}
A checked certificate can be valid yet insufficient, stale, mis-scoped or irrelevant to the authorized operating domain. \RPA{} makes the insufficiency explicit: it computes the outcomes that accepted conditional evidence still permits but an approved requirement forbids. The residual supports targeted repair without permitting an agent to move the acceptance boundary. Exclusion supports additionally identify which withdrawn certificates reopen an obligation, including common-cause loss of checker trust.

The propositions delimit the guarantees; finite oracles test composition and withdrawal; and a Z3-backed pilot exercises unbounded expression-level obligations and an inconclusive outcome. None establishes that an approved formal requirement captures all user intent. A separate non-atomic effect model explains why semantic reuse cannot authorize stale execution or fresh-key retry after uncertainty. The next step is a reviewed language adapter and external replication on real tasks, not a claim that a complete engineering system is already verified.

\section*{Artifact Availability and Disclosure}
The ancillary package contains the finite evaluator and oracle, exclusion-support index and withdrawal experiment, SMT-LIB runner and symbolic cases, 36 unit tests, generated JSON, all 123 SMT query/response pairs and reproduction instructions. These implement the models in this paper, not the public Agile-V runtime. No public archive DOI or artifact release is claimed. The proposed integration targets Agile-V Skills 3.11.0. OpenAI ChatGPT assisted with literature discovery, mathematical formulation, code generation, execution, critical revision and LaTeX preparation. These passes are not independent peer review. The named author is responsible for final verification and license selection before submission.

\end{document}